\pdfoutput=1
\documentclass[11pt]{article}
\newif\ifblind
\blindfalse
\usepackage[margin=1in]{geometry}
\usepackage[T1]{fontenc}
\usepackage[utf8]{inputenc}
\usepackage{lmodern}

\usepackage{amsmath,amssymb,graphicx,booktabs,array,float}
\usepackage{setspace,ragged2e,lineno}
\usepackage[font=small,labelfont=bf,justification=raggedright,singlelinecheck=false]{caption}
\renewenvironment{abstract}{\begin{center}\bfseries Abstract\end{center}}{\par}
\usepackage[super,sort&compress,numbers]{natbib}

\usepackage[hidelinks]{hyperref}
\hypersetup{pdftitle={A Differentiable Framework for Simultaneous Optimization of Catheter Positioning, Trajectory Curvature, and Dwell Times in HDR Brachytherapy},pdfauthor={\ifblind\else Joseph B. Schulz, Bryan P. Bednarz, John M. Floberg, Kristin A. Bradley, Jordan M. Slagowski\fi}}
\AtBeginDocument{\RaggedRight\setlength{\parindent}{1.5em}}
\title{A Differentiable Framework for Simultaneous Optimization\\ of Catheter Positioning, Trajectory Curvature,\\ and Dwell Times in HDR Brachytherapy}
\ifblind
\author{}
\else
\author{Joseph B. Schulz\textsuperscript{1,2}, Bryan P. Bednarz\textsuperscript{1}, John M. Floberg\textsuperscript{2},\\ Kristin A. Bradley\textsuperscript{2}, and Jordan M. Slagowski\textsuperscript{1,2}\\[1.5ex]
\small \textsuperscript{1}Department of Medical Physics, University of Wisconsin-Madison, Madison, Wisconsin, USA\\
\small \textsuperscript{2}Department of Radiation Medicine, University of Wisconsin-Madison, Madison, Wisconsin, USA}
\fi
\date{}
\begin{document}
\maketitle
\ifblind
\linenumbers
\else
\vspace{-2.5em}
\begin{center}
\begin{minipage}{0.9\linewidth}\small\RaggedRight
\textbf{Correspondence}\\
Joseph B. Schulz, Department of Medical Physics, School of Medicine and Public Health, University of Wisconsin-Madison, 1111 Highland Ave, Madison, WI 53705, USA. Email: \href{mailto:joey.schulz@wisc.edu}{joey.schulz@wisc.edu}\\[0.5ex]
Jordan M. Slagowski, Department of Radiation Medicine, University of Wisconsin-Madison, 600 Highland Ave, Madison, WI 53792, USA. Email: \href{mailto:slagowski@wisc.edu}{slagowski@wisc.edu}
\end{minipage}
\end{center}
\fi

\begin{abstract}
\textbf{Background:} High dose rate (HDR) brachytherapy planning is traditionally performed sequentially, with dwell times optimized after catheter implantation. Continuous joint optimization of catheter positions, catheter trajectory and dwell times could enable intraprocedural adaptation, improve target coverage and organ at risk (OAR) sparing, and reduce the number of implanted catheters required.

\textbf{Purpose:} To develop a framework for simultaneous catheter position selection, continuous path bending, and dwell time optimization through a differentiable dose kernel, and to evaluate computation time and catheter number reduction at comparable plan quality.

\textbf{Methods:} This proof of principle study included one HDR prostate and one gynecologic case. At each iteration, the differentiable TG-43 calculation reevaluated the source data at the current source-to-point distances and angles. Automatic differentiation computed gradients for dwell times and bounded catheter shifts and bends in one backward pass. A differentiable catheter count penalty suppressed weakly loaded candidates, while coordinate gradients adjusted the positions and bends of retained paths within the same objective. The penalty was increased gradually until a specified number of catheters remained, and those catheters were then refined without it. Plans were optimized end to end with this coupled objective, then rescored on complete structure masks and compared with the clinical plans after target normalization. As a control, dwell times alone were reoptimized on the clinical catheters with the same objective function. Catheter counts ranged from 16 to 4 for prostate and from 8 to 2 for gynecologic planning. 

\textbf{Results:} Specified counts reached 4 prostate and 2 gynecologic catheters, against 17 and 8 clinically. For gynecologic planning at matched high-risk clinical target volume (HR-CTV) D90, 5 moving catheters replaced 8 clinical catheters and lowered every OAR D2cc by 0.13 to 0.38 Gy. The homogeneity index rose from 0.52 to 0.72 and the conformation number from 0.55 to 0.70. Reoptimizing the clinical catheters alone raised the homogeneity index to 0.69 but left the conformation number at 0.53. Each OAR D2cc was below that of the reoptimized clinical catheters, and with 3 catheters no OAR D2cc exceeded the clinical value by more than 0.08 Gy. For prostate at matched planning target volume (PTV) V100, reoptimizing the 17 clinical catheters lowered target V150 from 25.3\% to 20.0\% and urethra D0.1cc by 0.62 Gy. Eight moving catheters replaced the 17 at the same V150, with rectum and bladder D2cc 0.45 and 0.63 Gy above clinical. Optimization took 2.1 to 3.0 min on a laptop.

\textbf{Conclusions:} Joint optimization allowed retained catheter paths and dwell loading to adapt as other candidates were suppressed. For prostate, the objective alone explained most of the gain over the delivered plan, and 8 moving catheters replaced 17. For gynecologic planning, 5 moving catheters replaced 8 and lowered every OAR dose and the high dose outside the target. Broader evaluation must address dose tradeoffs across patients and insertion feasibility.

\end{abstract}
\noindent\textbf{Keywords:} HDR brachytherapy, differentiable treatment planning, automatic differentiation, catheter selection, catheter bending, dwell time optimization

\section{Introduction}
\label{sec:introduction}

High dose rate (HDR) interstitial brachytherapy plan quality depends on patient anatomy, catheter implant geometry, and radioactive source dwell times. In a typical clinical workflow,  catheters are implanted, imaging is performed to characterize the implant geometry and patient anatomy, catheter positions are reconstructed, and targets and organs-at-risk (OARs) are contoured before dwell times are finally optimized. Catheter geometry is therefore generally determined before dose optimization, despite its direct influence on achievable target coverage and OAR sparing. Joint optimization of catheter positions, trajectory curvature, and dwell times could provide additional degrees of freedom to plan optimization, improve target coverage and OAR sparing, reduce the number of implanted catheters, and provide intraprocedural guidance for manual or robotic catheter placement.

Dwell times for fixed catheter geometries are commonly optimized using simulated annealing, linear programming, or direct optimization of dosimetric indices.\citep{lessard2001,alterovitz2006,siauw2011} More recently, methods have been developed to jointly optimize catheter placement and dwell times using either fixed candidate libraries or continuous geometric adjustments.\citep{deboeck2014,moren2021} Fixed path approaches select from predefined candidate catheter positions generated from geometric constructions or  templates,\citep{poulin2013,sachpazidis2019,guthier2017} or with a group sparsity penalty that removes entire catheters.\citep{wang2021,frank2023} Catheter selection also has been combined with robust prostate planning to account for placement uncertainty.\citep{schulz2026} Although these methods can identify favorable catheter configurations, retained catheters generally follow predefined paths, making results dependent on the initial candidate set for which computation time and memory increase with finer sampling resolution. Continuous optimization has been investigated for prostate catheter positioning,\citep{meer2020} and template-guided needle paths in cervical cancer using simulated annealing.\citep{yao2026} Other approaches have optimized template catheter placement, including oblique insertions, for cervical cancer using multicriteria optimization,\citep{lin2026} while a reinforcement learning agent has adjusted prostate needle positions and dwell times sequentially, one needle at a time.\citep{wangt2026}

While most existing approaches assume straight catheter trajectories, tendon-driven active needle platforms may enable curved catheter implants. In earlier planning studies of curvilinear HDR prostate brachytherapy summarized by Padasdao et al., the average number of required catheters decreased from 18.1 to 9.8 compared with a conventional rectilinear implant.\citep{padasdao2024} However, planning required manual mapping of curved catheter trajectories, which is time consuming and potentially dosimetrically suboptimal. Curved channels also have been incorporated into 3D printed gynecologic applicators and planned automatically with curvature constraints, including sampling-based motion planning.\citep{laan2019,straathof2024,garg2013,patil2015} More recently, Frank et al. optimized curved prostate catheter trajectories using an alternating block method that  updates dwell times, catheter groups, dwell positions, and trajectories cyclically.\citep{frank2024}

Updating catheter geometry and dwell times together requires gradients of the dose objective with respect to both. Automatic differentiation (AD) provides a general approach for calculating derivatives of a dose based objective with respect to treatment planning variables. Gradient based inverse planning is established in external beam radiotherapy, where the objective gradients often are derived analytically for a fixed dose influence matrix, as in the open-source planning toolkit matRad,\citep{wieser2017} while AD has been applied to treatment plan optimization and to propagate dose gradients to delivery parameters.\citep{liang2022,simko2026,wang2026} In brachytherapy, Jerg et al. applied AD to compute dose sensitivities to low dose rate prostate seed positions.\citep{jerg2024} For HDR catheter optimization, changes in catheter geometry affect both source position and source orientation at each dwell position. A differentiable dose operator could propagate these geometric changes through the dose calculation and provide gradients with respect to catheter geometry and dwell times in a single backward pass. Adding a penalty on the number of implanted catheters (catheter count penalty) to the same objective function could simultaneously suppress weakly loaded candidate catheters while the positions and curvatures of the retained catheters continue to be optimized. This could provide a complementary approach to alternating update schemes, by optimizing catheter use, path shape, and dwell times simultaneously within one objective function.  

The purpose of this study was to develop a differentiable framework that jointly optimizes catheter position, trajectory curvature, and dwell times in HDR brachytherapy, and to evaluate it as a proof of principle in one prostate and one gynecologic case. Because a fixed catheter count penalty does not directly determine the final number of catheters, a ramp and refine procedure was developed that makes the catheter count an input to optimization. Optimized plans were compared with clinical plans at matched target coverage across catheter counts. Additionally, the clinical catheters were reoptimized using the same objective function to separate the effect of catheter trajectory optimization from that of the objective function itself. Catheter curvature was constrained by user defined bounds and compared against reported limits for curved channels in 3D printed applicators,\citep{laan2019, straathof2024} and tendon-driven prostate needles implanted in a phantom.\citep{padasdao2024}  

\section{Materials and Methods}
\label{sec:methods}

\subsection{Overview}
\label{subsec:overview}

In conventional HDR brachytherapy pre-planning or planning, catheter geometry is fixed after the assumed or actual implantation, and only the dwell times are optimized. For a fixed geometry, the dose vector $\mathbf D$ is related to the dwell-time vector $\mathbf t$, as $\mathbf D=\mathbf A\mathbf t$, where $\mathbf A$ is a dose-rate influence matrix typically derived using the TG-43 formalism or a model-based dose calculation algorithm.\citep{rivard2004, beaulieu2012} In the framework presented here, catheter geometry is also an optimization variable. Candidate catheter paths are defined by a catheter geometry parameter vector $\mathbf q$, which determines the dwell positions and source axes. The dose-rate influence matrix therefore becomes a function of geometry, $\mathbf A(\mathbf q)$, and $\mathbf D=\mathbf A(\mathbf q)\mathbf t$.

\begin{figure}[H]
\centering
\includegraphics[width=0.68\linewidth]{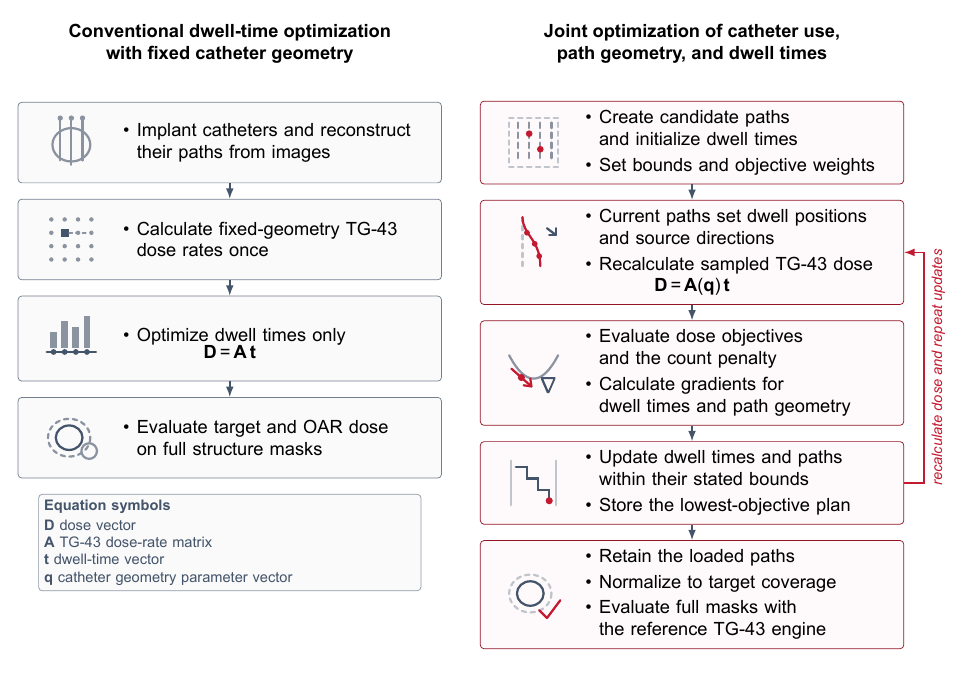}
\caption{Conventional fixed-geometry dwell-time optimization (left) and the joint optimization workflow developed in this study (right). In conventional planning, $\mathbf A$ is computed once after catheter reconstruction, and only $\mathbf t$ is optimized. In the joint workflow, candidate catheter paths define the dwell positions and source directions, and $\mathbf A(\mathbf q)$ and the dose at the sampled points are recalculated at each iteration. AD supplies the gradients used to update $\mathbf q$ and $\mathbf t$ simultaneously. User defined bounds limited each candidate's shift and bend (Section~\ref{subsec:variables-constraints}).}
\label{fig:method-overview}
\end{figure}

\textbf{Figure~\ref{fig:method-overview}} compares conventional fixed geometry dwell-time optimization with the joint optimization workflow. Both workflows accept a set of target and OAR contours as input. In the conventional approach, the implanted catheters are reconstructed from a set of images, the dose-rate influence matrix is computed, and dwell times are optimized to meet the planning objectives. In the proposed method, a set of candidate catheter paths is initialized and dose objectives are evaluated for the current state. Automatic differentiation computes gradients with respect to both $\mathbf t$ and $\mathbf q$ in a single backward pass, and both sets of variables are updated together at each optimization iteration, with $\mathbf q$ limited by user defined bounds on catheter shift and bend (Section~\ref{subsec:variables-constraints}). The framework was applied to one prostate and one gynecologic interstitial HDR case to demonstrate proof of principle.

\subsection{Differentiable TG-43 dose calculation}
\label{subsec:coordinate-operator}

\subsubsection{Dose calculation operator}

Dose rate was calculated using the TG-43 two dimensional line source formalism,\citep{rivard2004}
\begin{equation}
\dot D_{\mathrm{TG43}}(r,\theta)
=S_K\Lambda
\frac{G_L(r,\theta)}{G_L(r_0,\theta_0)}
g_L(r)F(r,\theta),
\qquad r_0=1\ \mathrm{cm},\quad \theta_0=90^\circ,
\label{eq:tg43-kernel}
\end{equation}
where $S_K$ is air kerma strength, $\Lambda$ is the dose rate constant, $G_L$ is the line source geometry function, $g_L$ is the radial dose function, and $F$ is the anisotropy function. All plans used a source strength of $S_K=40{,}820\ \mathrm{U}$ and AAPM/ESTRO consensus values for a Flexisource Ir-192 source.\citep{perezcalatayud2012}

For calculation point $\mathbf v_i$ ($i=1,\ldots,m$) and dwell position $\mathbf p_k$ ($k=1,\ldots,n$) with unit source axis $\mathbf a_k$, the distance $r_{ik}=\lVert\mathbf v_i-\mathbf p_k\rVert_2$ and the polar angle $\theta_{ik}$ between $\mathbf v_i-\mathbf p_k$ and $\mathbf a_k$ were recomputed whenever the catheter geometry changed, and $G_L$, $g_L$, and $F$ were reevaluated at these values. The radial dose function was interpolated linearly and the anisotropy function bilinearly. Points within 0.5 mm or beyond 120 mm of a dwell position were excluded, and small lower bounds on the distance terms kept the calculation defined near the source axis.

The dose rate at each calculation point was used to construct the dose rate influence matrix. Let $t_k$ be the dwell time in seconds at position $k$, and let $q_j$ denote a catheter translation or bend component in millimeters. For a given catheter geometry, $A_{ik}(\mathbf q)$ denotes the dose rate in $\mathrm{Gy\,s^{-1}}$ at calculation point $i$ from the source at dwell position $k$. The accumulated dose in Gy at $i$ was
\begin{equation}
D_i=\sum_{k=1}^{n}A_{ik}(\mathbf q)t_k
\label{eq:indexed-dose-model}
\end{equation}
or equivalently,
\begin{equation}
\mathbf D=\mathbf A(\mathbf q)\mathbf t,
\label{eq:geometry-dependent-matrix}
\end{equation}
where $\mathbf t$ contains all dwell times and $\mathbf q$ contains all geometry parameters. With geometry fixed, Eq.~\eqref{eq:geometry-dependent-matrix} reduces to $\mathbf D=\mathbf A\mathbf t$ with a constant influence matrix. Changing $\mathbf t$ changes how long the source dwells at each position, while changing $\mathbf q$ changes where the source dwells and how it is oriented, and therefore the distances and angles used to calculate $\mathbf A(\mathbf q)$.

\subsubsection{Objective gradients for dwell time and geometry}

Because the dose depends on both the dwell times and the catheter geometry, joint optimization requires gradients of the objective function with respect to $\mathbf t$ and $\mathbf q$. Let $\mathcal L_{\mathrm{dose}}(\mathbf D)$ denote the smooth target and OAR penalties, and let $\mathcal R(\mathbf t,\mathbf q)$ contain the catheter count and geometry penalties. The total objective is then
\begin{equation}
\mathcal L(\mathbf t,\mathbf q)
=
\mathcal L_{\mathrm{dose}}(\mathbf D)
+
\mathcal R(\mathbf t,\mathbf q).
\label{eq:total-objective}
\end{equation}
The gradient with respect to the dwell time at position $k$ is 
\begin{equation}
\frac{\partial\mathcal L}{\partial t_k}
=\sum_{i=1}^{m}
\frac{\partial\mathcal L_{\mathrm{dose}}}{\partial D_i}A_{ik}
+\frac{\partial\mathcal R}{\partial t_k}.
\label{eq:dwell-gradient}
\end{equation}
Here, $\partial\mathcal L_{\mathrm{dose}}/\partial D_i$ represents the sensitivity of the dose objective to the dose at calculation point $i$. The gradient with respect to the physical catheter geometry parameter $q_j$ is
\begin{equation}
\frac{\partial\mathcal L}{\partial q_j}
=\sum_{i=1}^{m}
\frac{\partial\mathcal L_{\mathrm{dose}}}{\partial D_i}
\left(\sum_{k=1}^{n}t_k\frac{\partial A_{ik}}{\partial q_j}\right)
+\frac{\partial\mathcal R}{\partial q_j}.
\label{eq:geometry-gradient}
\end{equation}
A catheter shift or bend changes the source-to-point distances and angles, and therefore $A_{ik}$. Automatic differentiation applies the chain rule through the dose calculation and geometry mapping to evaluate Eqs.~\eqref{eq:dwell-gradient} and \eqref{eq:geometry-gradient} for all dwell time and geometry variables in one backward pass.

\subsection{Catheter parameterization model}
\label{subsec:variables-constraints}

The geometry gradient in Eq.~\eqref{eq:geometry-gradient} depends on $\partial\mathbf A/\partial\mathbf q$, so dwell positions and source axes must change smoothly with $\mathbf q$. Moving each dwell position independently would add many variables, could disrupt dwell order and spacing, and could produce irregular paths that cannot be implanted. Each candidate catheter path was therefore parameterized by a few transverse shift and bend vectors applied to a straight initial path. This preserves dwell order and longitudinal spacing, produces a smooth path that bends in one direction, and, with the displacements bounded, guarantees a minimum radius of curvature. In this work, two application specific parameterizations were developed. Prostate catheters were allowed to shift at both ends and bend at the midpoint, while gynecologic catheters had a fixed entrance at the perineum but were allowed to move with insertion depth.

\subsubsection{Prostate catheter geometry}

For the prostate application, the framework was initialized as in template based brachytherapy with straight candidate catheters parallel to the patient's longitudinal (cranial-caudal or z) axis. Sixteen candidates were placed on a $4\times 4$ transverse grid spaced evenly within the 5th to 95th percentile transverse extent of the PTV Loading defined as the planning target volume (PTV) expanded isotropically by 5 mm. The number and placement of candidates are user choices, and the count was set independently of the catheters in the clinical implant. To break the symmetry of the regular grid, both ends of each candidate were initially shifted by 1 mm in a different direction, with the directions evenly spaced around a circle.  

\begin{figure}[H]
\centering
\includegraphics[width=0.74\linewidth]{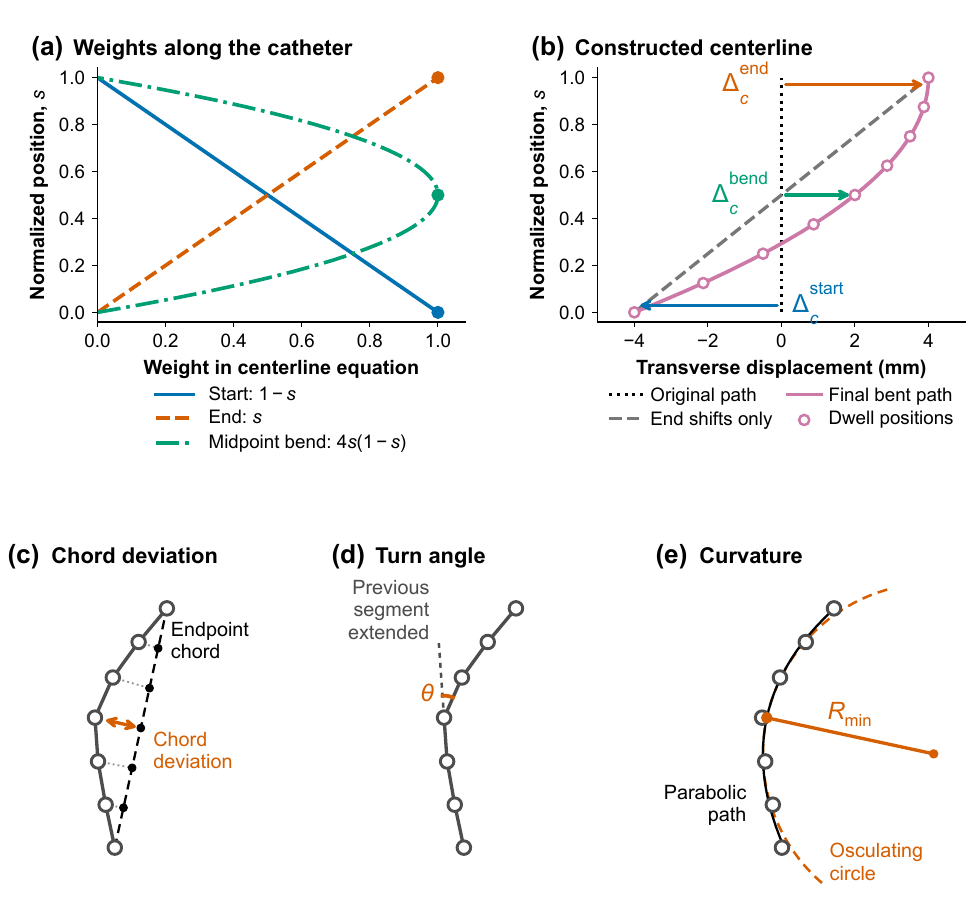}
\caption{Prostate catheter centerline parameterization \textbf{(a,b)} and path geometry measures \textbf{(c--e)}. Panels \textbf{(a,b)} use the normalized catheter coordinate $s$ on the vertical axis. \textbf{(a)} The start, end, and bend weighting functions are $1-s$, $s$, and $4s(1-s)$, respectively. \textbf{(b)} An example with $\Delta_c^{\mathrm{start}}=-4$ mm, $\Delta_c^{\mathrm{end}}=4$ mm, and $\Delta_c^{\mathrm{bend}}=2$ mm. The dotted vertical line is the original centerline. The start and end terms form the dashed straight path, while the bend term produces the solid curved path. Open circles denote dwell positions. Panels \textbf{(c--e)} show the geometry measures on an illustrative path with exaggerated curvature. \textbf{(c)} Chord deviation is the largest distance between a dwell position and the point at the same fraction of path length on the straight chord joining the first and last dwell positions. \textbf{(d)} The local turn angle $\theta$ is the angle between consecutive path segments. \textbf{(e)} The minimum radius of curvature $R_{\min}$ is the smallest value of $R=\lvert\mathbf p'\rvert^3/\lvert\mathbf p'\times\mathbf p''\rvert$ along the path, the radius of the circle that matches the path where it curves most tightly.}
\label{fig:prostate-centerline-schematic}
\end{figure}

For catheter $c$, the two component transverse displacements $\boldsymbol{\Delta}^{\mathrm{start}}_c$, $\boldsymbol{\Delta}^{\mathrm{end}}_c$, and $\boldsymbol{\Delta}^{\mathrm{bend}}_c$, in millimeters along the left--right and anterior--posterior axes, move the first end, the opposite end, and the midpoint, respectively. Let $s_{ck}\in[0,1]$ denote the relative position of dwell $k$ from one catheter end to the other. The catheter centerline was parameterized as
\begin{equation}
\begin{aligned}
\mathbf p_{ck,xy}
&=\mathbf p^0_{ck,xy}
+(1-s_{ck})\boldsymbol{\Delta}^{\mathrm{start}}_c
+s_{ck}\boldsymbol{\Delta}^{\mathrm{end}}_c\\
&\quad+4s_{ck}(1-s_{ck})\boldsymbol{\Delta}^{\mathrm{bend}}_c,
\qquad p_{ck,z}=p^0_{ck,z}.
\end{aligned}
\label{eq:catheter-centerline}
\end{equation}
\textbf{Figure~\ref{fig:prostate-centerline-schematic}a,b} shows how the three displacement terms combine to shift and bend one catheter path. Each start and end shift component was limited to 25 mm, and each midpoint bend component to 4 mm. Because the candidates are parallel to $z$, the radius of curvature of a candidate whose original dwell positions span a longitudinal length $L$ is at least $L^2/(8\lvert\boldsymbol{\Delta}^{\mathrm{bend}}_c\rvert)$ everywhere on the path. For a 40 mm candidate, this bound is 50 mm with one bend component at its 4 mm limit and 35 mm with both. These lie within the range 15.2 to 165.5 mm that Padasdao et al.\ planned for ten curvilinear prostate catheters, and implanted in a phantom with a tendon-driven active needle.\citep{padasdao2024}

\subsubsection{Gynecologic catheter geometry}

To demonstrate application to interstitial preplanning and the design of a patient-specific perineal template, the gynecologic model used 25 candidate entrances on a rectilinear grid with 5 mm spacing located within the projection of the high-risk clinical target volume (HR-CTV) expanded by 3 mm, onto the insertion plane. Each candidate catheter trajectory contained 17 dwell positions at 3 mm spacing beginning at the fixed entrance and extending along the cranial-caudal extent of the clinical dwell positions. Let $s_{ck}\in[0,1]$ denote the relative depth from the fixed entrance to the full catheter length, and let $\mathbf U_c$ be the $3\times 2$ matrix whose two columns are orthonormal vectors perpendicular to the initial catheter axis, along the anterior--posterior and left--right axes. The catheter path was then parameterized as
\begin{equation}
\mathbf p_{ck}=\mathbf p^0_{ck}
+s_{ck}\mathbf U_c\boldsymbol{\Delta}^{\mathrm{shift}}_c
+s_{ck}^2\mathbf U_c\boldsymbol{\Delta}^{\mathrm{bend}}_c,
\label{eq:syed-bent}
\end{equation}
where $\boldsymbol{\Delta}^{\mathrm{shift}}_c$ and $\boldsymbol{\Delta}^{\mathrm{bend}}_c$ are two component transverse displacement vectors in millimeters that add linear and quadratic displacement with depth, respectively. Each component of the shift and bend vectors was limited to 3 and 12 mm, respectively. Both effects vanish at the fixed entrance and increase with depth. As for the prostate model, the bend bound limits how tightly any path can curve, with a radius of curvature of at least $L^2/(2\lvert\boldsymbol{\Delta}^{\mathrm{bend}}_c\rvert)$, for an original dwell span $L$. For the 48 mm candidates with both bend components at the 12 mm limit, this radius is about 68 mm. Because the bounds are user defined, they can be set to match the curvature a delivery device can follow. Here, they ensured that every gynecologic path the optimizer could produce exceeded the 35 mm practical minimum for 6F plastic catheters and a 50 mm planning minimum for curved channels in printed cervical applicators.\citep{laan2019,straathof2024} The bounds used here have not yet been tested by inserting catheters. 

\subsection{Objective function}
\label{subsec:objective-functions}

The complete optimization problem coupled smooth dose objectives, a catheter count penalty, and a disease site specific geometry penalty,
\begin{equation}
\begin{aligned}
\underset{\mathbf t,\,\mathbf q}{\operatorname{minimize}}
\quad &
\mathcal L_{\mathrm{dose}}[\mathbf A(\mathbf q)\mathbf t]
+\mathcal L_{\mathrm{count}}(\mathbf t)
+\mathcal R_{\mathrm{geom}}(\mathbf q)\\
\text{subject to}\quad
&t_k\geq 0,\qquad k=1,\ldots,n,\\
&-q_j^{\max}\leq q_j\leq q_j^{\max},
\qquad j=1,\ldots,p.
\end{aligned}
\label{eq:complete-optimization-problem}
\end{equation}
The dose objectives are defined in Section~\ref{subsec:differentiable-dvh}. The remaining terms form $\mathcal R(\mathbf t,\mathbf q)=\mathcal L_{\mathrm{count}}(\mathbf t)+\mathcal R_{\mathrm{geom}}(\mathbf q)$ in Eqs.~\eqref{eq:dwell-gradient} and \eqref{eq:geometry-gradient}.

\subsubsection{Dose objectives}
\label{subsec:differentiable-dvh}

The optimizer used smooth approximations to dose-volume goals. For structure $S$ with $N_S$ sampled points, the percentage volume receiving at least dose $d$ was approximated by replacing the hard threshold with a sigmoid,\citep{nguyen2020,zhang2020}
\begin{equation}
\widetilde V_d(S)=\frac{100}{N_S}\sum_{i\in S}
\frac{1}{1+\exp[-\alpha(D_i-d)]},
\label{eq:soft-volume}
\end{equation}
so that points well below $d$ contribute approximately zero, points above $d$ approximately one, and points near $d$ change smoothly. OAR doses were represented by the log-mean-exp quantity
\begin{equation}
\widetilde D_{\mathrm{hot}}(S)=\alpha^{-1}\log\!\left[\frac{1}{N_S}\sum_{i\in S}\exp(\alpha D_i)\right],
\label{eq:soft-max}
\end{equation}
which has units of Gy and weights the highest doses most heavily. The parameter $\alpha$ controls the transition width. All objectives used $\alpha=2$ Gy$^{-1}$. Each objective contributed a weighted squared penalty when its smooth surrogate violated the goal,
\begin{equation}
\begin{aligned}
\mathcal L_{\mathrm{dose}}&=\sum_g \mathcal L_g,\\
\mathcal L_g&=w_g
\begin{cases}
\left[\max\!\left(0,v_g^{\min}-\widetilde V_{d_g}(S_g)\right)\right]^2,
& \text{target lower-volume goal},\\
\left[\max\!\left(0,\widetilde V_{d_g}(S_g)-v_g^{\max}\right)\right]^2,
& \text{upper-volume goal},\\
\left[\max\!\left(0,\widetilde D_{\mathrm{hot}}(S_g)-d_g^{\max}\right)\right]^2,
& \text{OAR upper-dose goal},
\end{cases}
\end{aligned}
\label{eq:clinical-dose-loss}
\end{equation}
where $g$ indexes the objectives, $S_g$ is the structure to which objective $g$ applies, $w_g$ is its weight, $d_g$ is the dose level of a volume goal in Gy, $v_g^{\min}$ and $v_g^{\max}$ are the lower and upper volume goals as percentages of the structure volume, and $d_g^{\max}$ is the upper dose goal for the hot-dose surrogate in Gy. The weights set each term's relative contribution to the objective.

The coverage terms penalized the plan only below their volume goals. High-dose volume terms used $v_g^{\max}=0\%$, so their penalties remained active as the high-dose volume decreased. The exception was gynecologic HR-CTV V150, which used a 30\% goal and weight 10, with zero penalty below the goal. All OAR hot-dose terms used $d_g^{\max}=0$ Gy, so each term equaled $w_g\widetilde D_{\mathrm{hot}}(S_g)^2$ and continued to penalize OAR dose throughout optimization.

Target high-dose terms sampled only points inside the target, so a hot spot displaced just outside it could escape these penalties. A shell penalty therefore applied a soft V150 goal of $v_g^{\max}=0\%$ (the upper-volume case of Eq.~\eqref{eq:clinical-dose-loss}) to exterior voxels in a 5 mm shell around PTV Loading for prostate and a 10 mm shell around the HR-CTV for gynecologic planning.

\subsubsection{Catheter count penalty}
\label{subsec:catheter-count}

The number of active catheters was approximated by
\begin{equation}
\widetilde N(\mathbf t)=\sum_{c\in\mathcal C}\frac{T_c}{T_c+\tau},
\qquad T_c=\sum_{k\in c}t_k,\qquad \tau>0,
\label{eq:smooth-catheter-count}
\end{equation}
where $\mathcal C$ is the set of candidate catheters and $T_c$ is the total dwell time in catheter $c$. Each catheter contributes zero when unloaded, one half at $T_c=\tau$, and approaches one as loading increases. All runs with the count penalty used $\tau=1$ s. The catheter count penalty and its gradient are given by
\begin{equation}
\mathcal L_{\mathrm{count}}=\lambda_c\widetilde N(\mathbf t),
\qquad
\frac{\partial\mathcal L_{\mathrm{count}}}{\partial t_k}
=\frac{\lambda_c\tau}{(T_c+\tau)^2},\quad k\in c.
\label{eq:catheter-count-loss}
\end{equation}
The gradient depends only on the catheter total $T_c$, so every dwell position in a catheter receives the same gradient from the count penalty. Its magnitude is largest at low $T_c$, so the penalty suppresses lightly loaded catheters as a group while having little effect on heavily loaded catheters. 

A fixed $\lambda_c$ controls the penalty on catheter use but not the resulting count, and in preliminary runs the count changed in uneven steps as $\lambda_c$ increased. Plans were therefore optimized for a specified count $N$ directly, in two phases. In the first (ramp) phase, $\lambda_c$ was increased gradually, rising linearly from zero. At the first update at which the number of active ($T_c>1$ s) catheters reached $N$, those $N$ catheters were kept, the other candidates were removed by holding their dwell times at zero, and the count penalty was switched off. In the second (refine) phase, the dwell times and paths of the kept catheters were optimized on the dose objectives alone for 2000 updates with a decreasing learning rate, and the plan with the lowest objective value was returned.

\subsubsection{Geometry penalties}

Geometry penalties were applied only for prostate planning to discourage unnecessary catheter bending and to keep dwell positions inside the PTV Loading zone. The bend penalty favored straight trajectories so that catheters curved only when bending improved the dose objective or kept dwell positions inside PTV Loading. For the loading penalty, each voxel of the optimization grid was assigned its distance in millimeters to the nearest PTV Loading voxel, which is zero inside PTV Loading. This distance, $\phi_{\mathrm{load}}$, was interpolated trilinearly to each dwell position. The prostate penalty was
\begin{equation}
\mathcal R_{\mathrm{geom}}(\mathbf q)
=\underbrace{\lambda_b\sum_{c\in\mathcal C}
\lVert\boldsymbol{\Delta}^{\mathrm{bend}}_c\rVert_2^2}_{\text{bend penalty}}
+\underbrace{\frac{\lambda_{\mathrm{load}}}{K}
\sum_{c,k}\phi_{\mathrm{load}}\!\left(\mathbf p_{ck}(\mathbf q)\right)^2}_{\text{loading penalty}},
\label{eq:prostate-site-penalty}
\end{equation}
where $\lambda_b$ and $\lambda_{\mathrm{load}}$ are the bend and loading penalty weights, and $K$ is the total number of candidate dwell positions. Endpoint shifts carried no penalty, allowing candidates to translate or tilt as straight paths within their bounds and the loading penalty. The loading penalty applied to every candidate dwell position, independent of its dwell time, and did not constrain the complete insertion path. Gynecologic planning used no additional geometry penalty ($\mathcal R_{\mathrm{geom}}=0$), because the entrance positions remained fixed and the shift and bend bounds kept the paths within or near the target.

\subsection{Optimizer}
Each iteration calculated the dose and the total objective, obtained gradients for all variables in one backward pass, and updated the dwell times and geometry variables simultaneously using the Adam optimizer.\citep{kingma2015} Dwell times were optimized in units of seconds and constrained to be nonnegative after each step. Runs targeting a specific catheter count used the ramp and refine phases described in Section~\ref{subsec:catheter-count}. Initial learning rates were 1.0 s per update for dwell times and 0.05 per update for the dimensionless geometry variables. Both learning rates decreased to one tenth of their initial values over the run with a cosine scheduler.

Each geometry parameter was constrained within its bound using a smooth mapping from an unconstrained optimizer variable $u_j$, $q_j=q_j^{\max}\tanh(u_j)$, so that $\lvert q_j\rvert <q_j^{\max}$. This mapping scales the geometry variables to a common dimensionless range, allowing a single learning rate to be used despite physical bounds ranging from 3 to 25 mm. Without this mapping, different learning rates would have been needed to accommodate the different parameter bounds.

The global gradient norm was clipped at $2\times10^4$. The cap matters when an OAR voxel lies next to a candidate dwell position. Because of the inverse square falloff, the dose and gradient at that voxel are then orders of magnitude larger than elsewhere, and a single uncapped step distorts the running averages of past gradients that Adam uses to scale its later steps.

Optimization ran on the central processing unit (CPU) of an Apple M3 Pro laptop computer (18 GiB RAM, macOS 15.7.9) with Python 3.12.2, NumPy 2.0.2, and PyTorch 2.10.0, without a graphics processing unit (GPU). Reported optimization times include dose calculation, objective and gradient calculation, optimizer updates, and progress recording.

\subsection{Clinical cases, numerical experiments, and plan evaluation}
\label{subsec:endpoint-evaluation}
\label{subsec:study-design}

\subsubsection{Clinical cases and calculation grids}

This retrospective study, approved by the institutional review board, evaluated one prostate interstitial case and one gynecologic interstitial case. CT images, contours, and clinical plans were imported from DICOM. Optimization started with newly generated candidate catheters that were independent of the clinical implant. Optimization used 2 mm isotropic grids (0.008 cc), from which the objective samples were drawn. All reported dosimetric endpoints, for both clinical and optimized plans, were recalculated on 1 mm isotropic grids (0.001 cc) with complete structure maps.

\subsubsection{Numerical experiments}
Three sets of experiments were performed to evaluate the effect of catheter count on plan quality, to separate the contribution of catheter geometry from that of the objective, and to test the role of the prostate geometry penalties. First, catheter count sweep runs varied $N$ over 16, 12, 10, 8, 6, and 4 for prostate and 8, 6, 5, 4, 3, and 2 for gynecologic planning, using the ramp and refine procedure. Within each site, runs began from the same set of newly generated candidates (16 prostate and 25 gynecologic), with the same dose objective. Plans with 8 and 6 prostate catheters and 5 and 3 gynecologic catheters were selected for further dosimetric evaluation based on the tradeoff between objective value and catheter count.

Second, clinical catheter reoptimization varied only dwell times on the fixed clinical catheter geometry (17 prostate and 8 gynecologic catheters), using the same dose objective as the count sweep. Comparisons with the jointly optimized plans separated the effect of the objective from that of catheter geometry optimization. The delivered clinical plans also were scored without reoptimization as references.

Finally, penalty control experiments used the prostate model with fixed $\lambda_c$, $\tau=1$ s and no ramp and refine procedure. Three control experiments each changed one weight, setting $\lambda_{\mathrm{load}}=0$ to remove the loading penalty, $\lambda_b=0$ to remove the bend penalty, or decreasing $\lambda_{\mathrm{load}}$ tenfold.

The reported measures for the penalty control experiments were the share of dwell time outside the PTV Loading, the largest distance of an active dwell position outside PTV Loading ($\phi_{\mathrm{load}}$, mm), V150 outside PTV Loading (cc), median chord deviation (mm), minimum radius of curvature (mm), minimum separation between active catheter paths (mm), and objective function value.

\subsubsection{Dosimetric endpoints and normalization}

All reported clinical endpoints were calculated from dose volume histograms of complete structures, independently of the optimization surrogates. $V_d$ is the percentage of a structure receiving at least dose $d$. $D_{90}$ and $D_{10}$ denote the minimum dose to 90\% and 10\% of the structure, and $D_{2\,\mathrm{cc}}$ and $D_{0.1\,\mathrm{cc}}$ are the minimum dose to the hottest 2 cc and 0.1 cc. V100, V150, and V200 refer to 100\%, 150\%, and 200\% of the reference dose, 15 Gy for prostate\citep{hoskin2013,morton2014,henry2022} and 7 Gy for gynecologic planning.\citep{potter2018} These reference doses set the normalization and isodose levels and do not specify a fractionation schedule. The conformation number $\mathrm{CN}=(\mathrm{TV}_{\mathrm{RI}}/\mathrm{TV})(\mathrm{TV}_{\mathrm{RI}}/V_{\mathrm{RI}})$ is the product of the fraction of the target volume TV covered by the reference isodose and the fraction of the reference isodose volume $V_{\mathrm{RI}}$ inside the target, where $\mathrm{TV}_{\mathrm{RI}}$ is the target volume receiving at least the reference dose, so that it equals one for an ideal plan.\citep{vantriet1997} The homogeneity index $\mathrm{HI}=(V_{100}-V_{150})/V_{100}$ is the fraction of the covered target volume receiving less than 150\% of the reference dose, so a plan with less high dose inside the target has a higher HI.\citep{wu1988}

To compare OAR doses at equal coverage, each prostate plan was scaled to PTV $V_{100}=95\%$ and each gynecologic plan to HR-CTV $D_{90}=7$ Gy. Where objective values are compared, the normalized dose objective value without the target coverage term is reported. The clinical plan was never optimized against this objective, so its objective value serves only as a reference value. 

\subsubsection{Catheter path geometry}

Path geometry was evaluated from the ordered dwell positions of each active catheter (\textbf{Figure~\ref{fig:prostate-centerline-schematic}c--e}). Chord deviation was the largest distance between a dwell position and the point at the same fractional arc length on the straight chord joining the first and last dwell positions. The median and maximum chord deviations across active catheters were reported. The radius of curvature of a path $\mathbf p(u)$ is
\begin{equation}
R(u)=\frac{\lvert\mathbf p'(u)\rvert^{3}}{\lvert\mathbf p'(u)\times\mathbf p''(u)\rvert},
\label{eq:radius-of-curvature}
\end{equation}
where primes denote derivatives with respect to the path parameter $u$. Each optimized path is a parabola in its model parameter, the unchanged longitudinal coordinate $z$ for prostate and the relative depth along the candidate for gynecologic planning, so $\mathbf p''$ is constant and set by the bend vector, for example $\partial^2\mathbf p/\partial z^2=-8\boldsymbol{\Delta}^{\mathrm{bend}}_c/L^2$ for prostate. A quadratic in $u$ fitted to the dwell positions of each active catheter therefore gives $\mathbf p'$ and $\mathbf p''$ exactly. The reported radius is the minimum of $R$ over the dwell span and across the plan. The clinical catheters are not parabolas, so for them Eq.~\eqref{eq:radius-of-curvature} was applied to a quadratic fitted to the ordered dwell positions by projection onto the endpoint chord, following Padasdao et al., who fitted a quadratic polynomial to each planned trajectory to obtain its radius of curvature.\citep{padasdao2024} This radius was compared with the 50 mm limit that Straathof et al.\ imposed as a maximum local curvature of 1/50 mm$^{-1}$ on planned applicator channels.\citep{straathof2024} 

\section{Results}
\label{sec:results}

\subsection{Optimization performance}
\label{subsec:optimization-results}

\begin{figure}[H]
\centering
\includegraphics[width=0.85\linewidth]{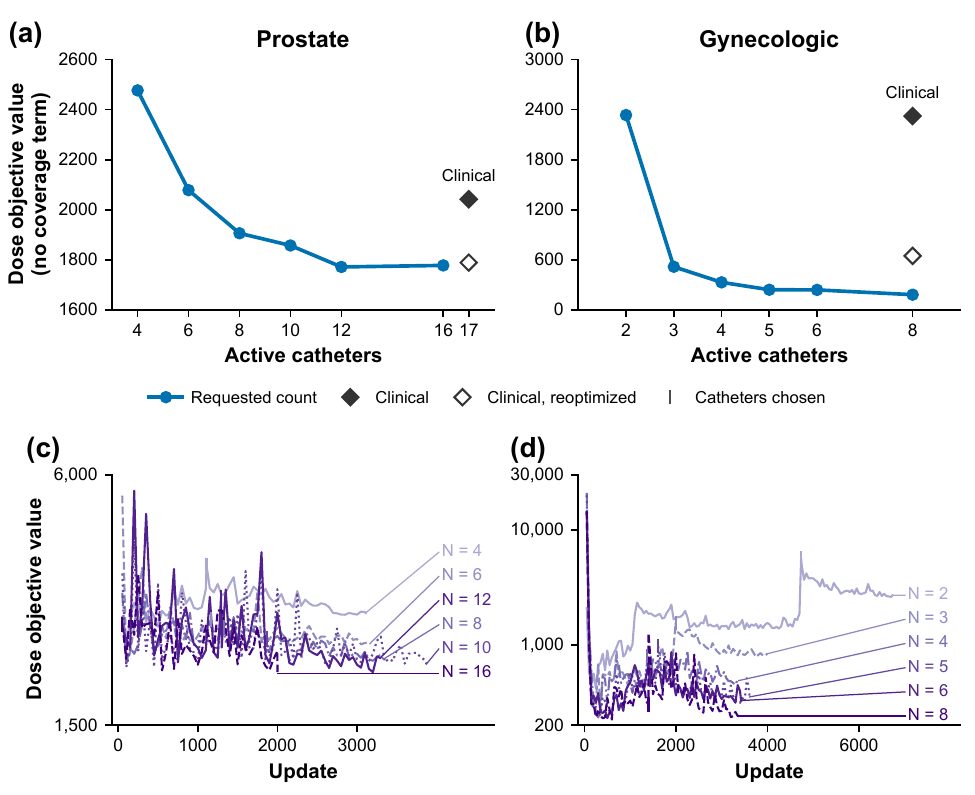}
\caption{Dose objective value against catheter count. \textbf{(a,b)} Dose objective value without the target coverage term after normalization, against the active catheter count, for the plans optimized at each specified count (connected circles), the clinical plan (filled diamond), and the clinical catheters with reoptimized dwell times (open diamond, with a bar spanning three repeated optimizations). \textbf{(c,d)} Dose objective value on complete masks during each optimization at a specified count, recorded every 50 updates before normalization and without the count, loading, and geometry penalties. The gynecologic objective value rises as the ramping count weight removes catheters, with the largest steps as the last catheter to be removed loses its dwell time just before the kept catheters are chosen (ticks), and it falls during refinement at most counts.}
\label{fig:count-tradeoff}
\end{figure}

\textbf{Figure~\ref{fig:count-tradeoff}a,b} presents the dose objective value as a function of the number of active catheters for the optimized plans, clinical plans, and clinical catheter configurations with reoptimized dwell times. Because all plans were normalized to provide equivalent coverage, the plotted objective excludes the target coverage term. The ramp and refine procedure produced exactly $N$ active catheters in every run as shown in \textbf{Figure~\ref{fig:count-tradeoff}c,d}. Reoptimizing dwell times on the clinical catheter configurations reduced the dose objective by 12.4\% for prostate (2042 to 1789, $N=17$) and 72.2\% for gynecologic planning (2323.4 to 646.8, $N=8$). These plans isolate the effect of dwell time optimization from catheter geometry changes and serve as references for subsequent comparisons.

For prostate planning, optimizing catheter position and curvature further reduced the objective by 0.7\% with 16 catheters (1777) and 1.0\% with 12 catheters (1771) relative to the reference, indicating slight improvements in plan quality despite fewer catheters. With even fewer catheters, the objective increased by 3.8\% ($N=10$), 6.5\% ($N=8$), 16.2\% ($N=6$), and 38.5\% ($N=4$), indicating progressively worsening plan quality. Improvements were larger for gynecologic planning. Geometry optimization reduced the objective by 72.0\% (181.2 versus 646.8) for the clinical number of catheters ($N=8$). The objective remained below the reference with 6 (63.1\%), 5 (62.8\%), 4 (49.1\%), and 3 catheters (20.2\%), indicating superior plan quality with reduced catheter counts relative to the clinical configuration. The objective exceeded the reference only with 2 catheters (261.0\%, 2334.9), indicating worse plan quality. Based on these tradeoffs, treatment plans with 8 and 6 prostate catheters, and 5 and 3 gynecologic catheters were selected for further dosimetric evaluation. For prostate, 8 catheters was the lowest count that achieved an objective below the original clinical plan. For gynecologic planning, 3 catheters was the lowest count that achieved an objective below the clinical configuration reoptimization reference value.

\begin{figure}[H]
\centering
\includegraphics[width=0.85\linewidth]{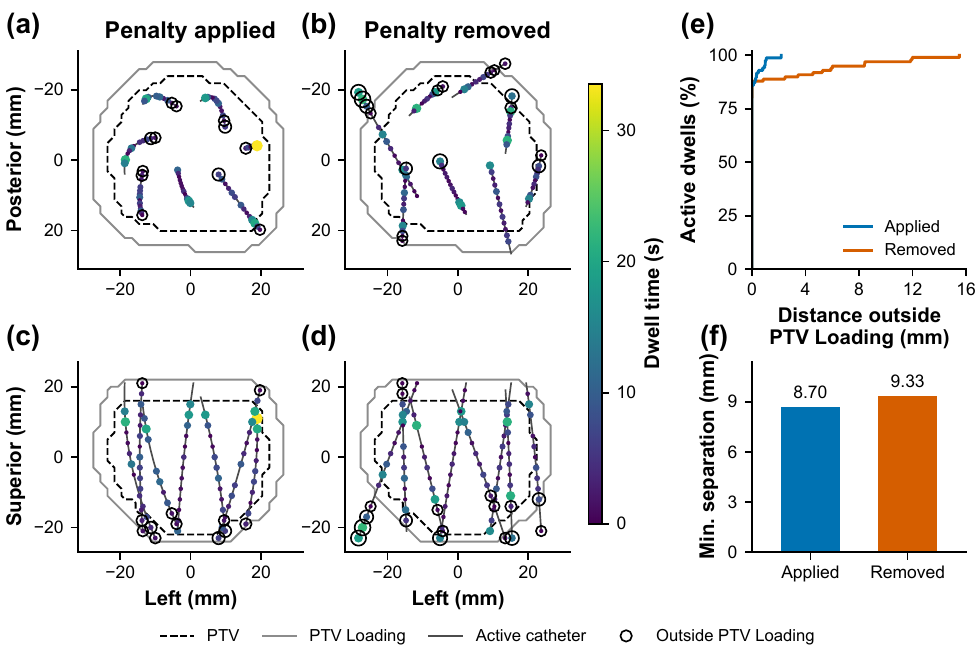}
\caption{Effect of the loading penalty on prostate catheter geometry at a fixed $\lambda_c$. Panels \textbf{(a,b)} show transverse and \textbf{(c,d)} coronal projections with the penalty applied and removed, centered on the planning target volume (PTV) centroid. The plans kept 7 and 8 catheters, with 12 and 17 active dwells outside PTV Loading. The PTV is dashed and PTV Loading is solid. Markers share one dwell time scale, and open circles mark active dwells outside PTV Loading on the 2 mm optimization grid. Trilinear interpolation can classify dwells within one voxel of the represented boundary as outside PTV Loading. Panel \textbf{(e)} gives the cumulative distribution of distances from active dwell positions to the nearest PTV Loading voxel, with zero distance inside PTV Loading. Panel \textbf{(f)} gives the minimum 3D separation between represented active catheter paths. Both solutions use the same normalization rule.}
\label{fig:loading-penalty}
\end{figure}

\label{subsec:catheter-penalty}
In the penalty control experiments, removing the loading penalty increased dwell time outside PTV Loading and straightened the active paths. The reference plan with a fixed count weight had 7 catheters and 2.21\% of its dwell time outside PTV Loading. Removing the loading penalty left 8 catheters and raised the share of dwell time outside PTV Loading to 12.24\%. The largest distance of an active dwell position outside PTV Loading rose from 2.19 to 15.50 mm, and V150 outside PTV Loading rose from 0.51 to 1.51 cc (\textbf{Figure~\ref{fig:loading-penalty}}). Without the loading penalty, median chord deviation was 0.34 versus 1.40 mm, and the minimum radius of curvature was 380 versus 47 mm. The objective value was 10\% lower (1816 versus 2020), and target V150 was lower (17.62\% versus 21.71\%). Total dwell time was 10\% longer, and the plan kept one more catheter. Lowering $\lambda_{\mathrm{load}}$ left 6 catheters and 3.25\% of the dwell time outside PTV Loading.

Removing the bend penalty left 6 catheters instead of 7. Median chord deviation rose from 1.40 to 5.34 mm, and the minimum radius of curvature fell from 47 to 25 mm. The objective value was 0.7\% higher (2035 versus 2020). Neither penalty enforces a minimum catheter separation. The minimum separation between represented active paths was 8.70 mm with both penalties, 9.33 mm without the loading penalty, and 6.68 mm without the bend penalty.

\subsection{Dosimetric plan evaluation}
\label{subsec:plan-results}

\begin{figure}[H]
\centering
\includegraphics[width=0.8\linewidth]{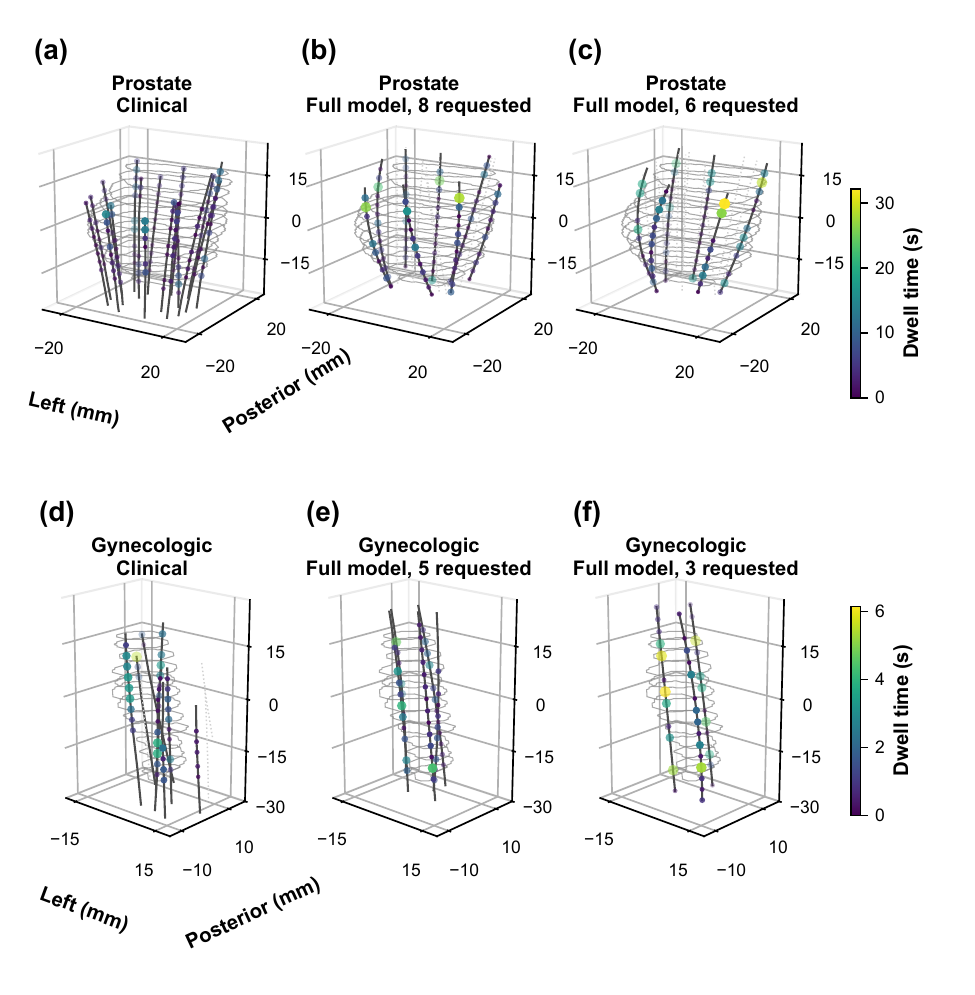}
\caption{Clinical and optimized catheter geometries and dwell times for prostate \textbf{(a--c)} and gynecologic plans \textbf{(d--f)}. Clinical plans are in \textbf{(a,d)}, optimized plans with 8 prostate and 5 gynecologic catheters are in \textbf{(b,e)}, and optimized plans with 6 and 3 catheters are in \textbf{(c,f)}. Coordinates are relative to each target centroid, with the vertical axis pointing superior. Panel titles give the specified catheter count of each optimized plan (Full model, $N$ requested). Within each row, panels share axis limits and a fixed viewing angle to facilitate direct comparison. Light gray rings outline the rasterized target volume. Markers show dwells above 0.1 s and are colored and sized by dwell time on a common scale within each row for a 40,820 U (10 Ci) source.}
\label{fig:catheter-geometry}
\end{figure}

\begin{figure}[H]
\centering
\includegraphics[width=0.8\linewidth]{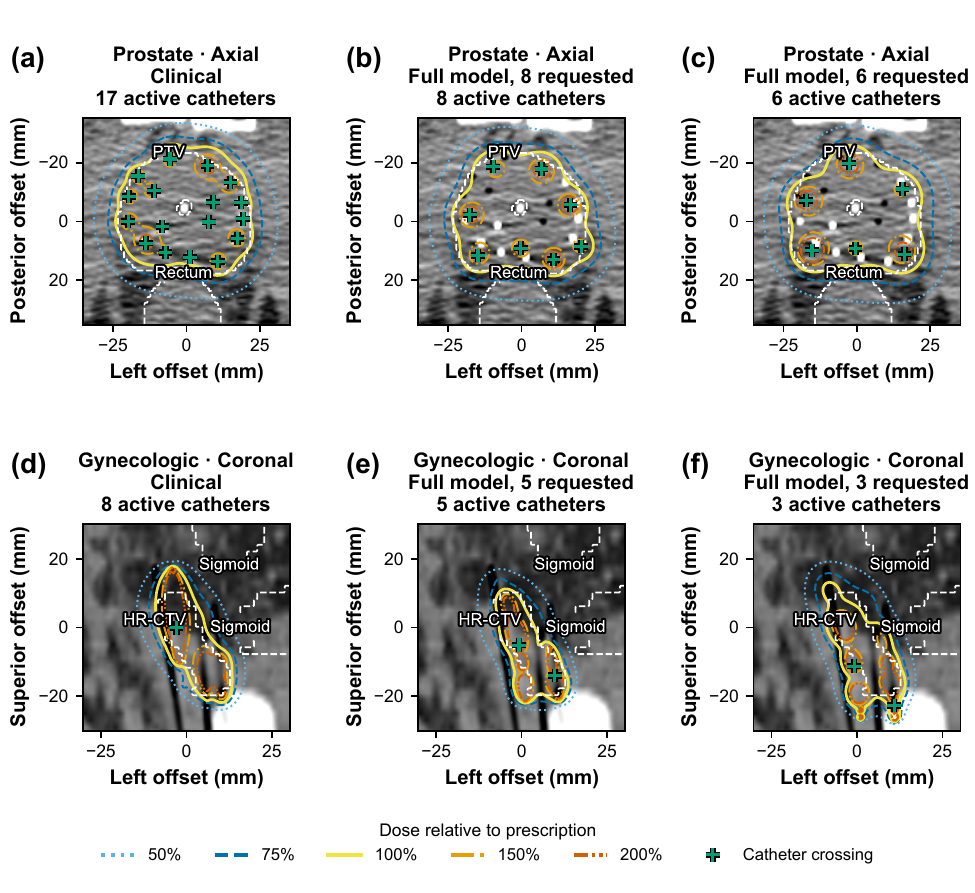}
\caption{Normalized isodose distributions for prostate \textbf{(a--c)} and gynecologic planning \textbf{(d--f)}. Clinical plans are in \textbf{(a,d)}, optimized plans with 8 prostate and 5 gynecologic catheters are in \textbf{(b,e)}, and 6 and 3 catheters are in \textbf{(c,f)}. The prostate row uses an axial plane through the target centroid and the gynecologic row a coronal plane 5 mm anterior to the centroid, through the clinical implant. Structure contours are white dashed lines, and the unlabeled central contour in \textbf{(a--c)} is the urethra. Green crosses mark where active catheters (more than 1 s total unscaled dwell time) cross the displayed plane, interpolated between consecutive dwell positions.}
\label{fig:normalized-isodoses}
\end{figure}

\begin{figure}[H]
\centering
\includegraphics[width=0.9\linewidth]{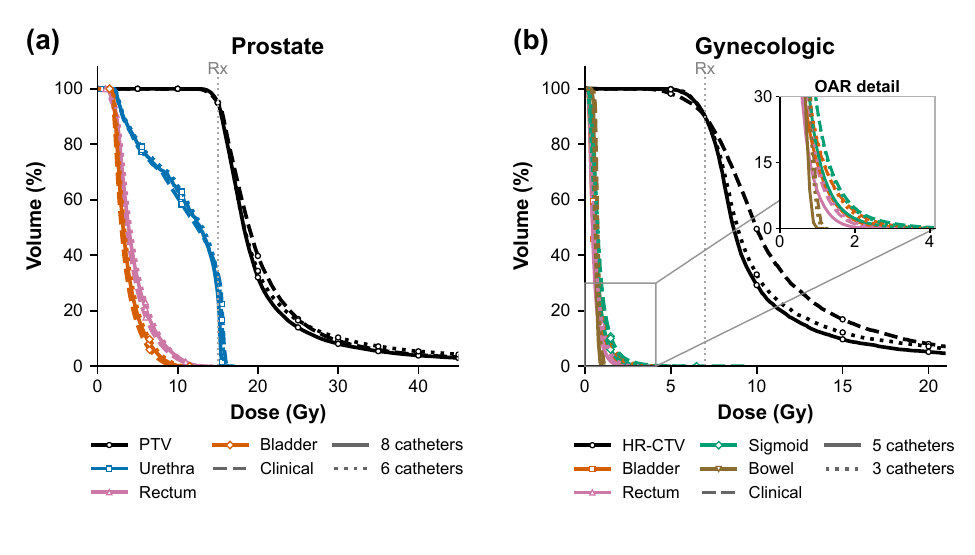}
\caption{Clinical and optimized dose volume histograms after normalization to prostate V100=95\% \textbf{(a)} or gynecologic HR-CTV D90=7 Gy \textbf{(b)}. The optimized plans used 8 prostate and 5 gynecologic catheters (solid lines) or 6 prostate and 3 gynecologic catheters (dotted lines). Each dose axis spans three times its site's prescription, giving ranges of 0 to 45 Gy and 0 to 21 Gy. Clinical plans are shown as dashed lines. The right ureter and the reoptimized clinical plans are not shown. The inset in \textbf{(b)} enlarges the OAR curves at low dose.}
\label{fig:plan-comparison}
\end{figure}

\textbf{Figure~\ref{fig:catheter-geometry}} shows the clinical catheter configurations and the optimized geometries with 8 and 6 catheters for prostate, and 5 and 3 catheters for gynecologic plans. The optimized trajectories adapted to the target geometry, including changes in catheter position and curvature to follow the target shape. Example isodose distributions and catheter geometries are shown in \textbf{Figure~\ref{fig:normalized-isodoses}}, and the corresponding dose volume histograms are presented in \textbf{Figure~\ref{fig:plan-comparison}}. Despite fewer catheters relative to the clinical plans, the optimized plans maintained similar target coverage and OAR sparing to the clinical plans. \textbf{Tables~\ref{tab:prostate-results} and \ref{tab:gyn-results}} summarize dosimetric endpoints, plan quality metrics, and catheter geometry characteristics. 

The prostate clinical plan contained 17 implanted catheters which were reduced by 52.9\% and 64.7\% to 8 and 6 catheters, respectively. At matched PTV V100, the 8 catheter plan reduced V150 from 25.3\% to 20.0\%, V200 from 9.2\% to 8.1\%, and urethra D0.1cc from 15.8 Gy to 15.4 Gy (105.4\% to 102.4\% of the 15 Gy prescription). These improvements in target dose homogeneity and urethral sparing were accompanied by slight increases in rectum D2cc (8.84 to 9.29 Gy, 58.9\% to 61.9\%), bladder D2cc (7.64 to 8.27 Gy, 50.9\% to 55.1\%), and total dwell time (4.2\%). 

The gynecologic clinical plan contained 8 catheters. Geometry optimization reduced catheter count by 37.5\% and 62.5\% to 5 and 3 catheters, respectively. After normalization to the same HR-CTV D90 target coverage, the 5 catheter plan reduced target V150 from 42.9\% to 25.0\% and V200 from 20.1\% to 11.6\% which increased homogeneity index from 0.52 to 0.72. Reoptimizing dwell times on the clinical catheters alone reduced V150 to 27.7\% and raised HI to 0.69. The objective thus accounted for most of the homogeneity gain. The 5 catheter plan reduced bladder, rectum, sigmoid, and bowel dose (D2cc) by 0.30, 0.23, 0.38 and 0.13 Gy, respectively, and right ureter D0.1cc by 0.60 Gy. The conformation number increased from 0.55 to 0.70. These results indicate improved target dose homogeneity, conformity, and OAR sparing at matched target coverage despite using fewer catheters. The 3 catheter plan also improved HI, to 0.68, and reduced the dose to every OAR except the rectum for which D2cc increased by 0.08 Gy. The conformation number (0.56) was similar to the 8 catheter clinical plan. 

\begin{table}[H]
\centering
\caption{Prostate plan characteristics. The clinical catheters with reoptimized dwell times, and full joint optimization at two specified catheter counts are compared at matched target coverage.}
\label{tab:prostate-results}
\footnotesize
\setlength{\tabcolsep}{4pt}
\begin{tabular}{lrrrr}
\toprule
Quantity & Clinical & \shortstack{Clinical\\reoptimized} & \shortstack{Optimized\\8 catheters} & \shortstack{Optimized\\6 catheters} \\
\midrule
Active catheters & 17 & 17 & 8 & 6 \\
Target D90 (Gy) & 15.66 & 15.39 & 15.47 & 15.59 \\
Target V100 (\%) & 94.98 & 94.99 & 94.99 & 94.99 \\
Target V125 (\%) & 51.56 & 45.15 & 43.83 & 45.02 \\
Target V150 (\%) & 25.32 & 20.00 & 20.04 & 22.67 \\
Target V200 (\%) & 9.20 & 7.21 & 8.09 & 10.38 \\
Urethra D0.1cc (Gy) & 15.81 & 15.19 & 15.36 & 15.65 \\
Urethra D10 (Gy) & 15.73 & 15.14 & 15.29 & 15.59 \\
Rectum D2cc (Gy) & 8.84 & 9.12 & 9.29 & 9.44 \\
Bladder D2cc (Gy) & 7.64 & 7.50 & 8.27 & 8.64 \\
Conformation number (CN) & 0.70 & 0.68 & 0.68 & 0.66 \\
Homogeneity index (HI) & 0.73 & 0.79 & 0.79 & 0.76 \\
Total dwell time (s) & 474.8 & 476.3 & 494.7 & 521.0 \\
Active dwells & 146 & 133 & 97 & 69 \\
Chord deviation, median (max) (mm) & 0.25 (0.49) & 0.25 (0.49) & 1.59 (4.13) & 2.07 (4.36) \\
Minimum radius of curvature (mm) & 228.8 & 228.8 & 45.5 & 43.5 \\
Optimization time (min) & -- & -- & 2.8 & 3.0 \\
\bottomrule
\end{tabular}
\par\smallskip\begin{minipage}{0.92\linewidth}\footnotesize\raggedright Dose endpoints and dwell times are after normalization to PTV V100 = 95\%, with dwell times for a 40,820 U source. Active catheters have more than 1 s total dwell time, and active dwells more than 0.1 s.\end{minipage}

\end{table}

\begin{table}[H]
\centering
\caption{Gynecologic plan characteristics. The clinical catheters with reoptimized dwell times, and full joint optimization at two specified catheter counts are compared at matched target coverage.}
\label{tab:gyn-results}
\footnotesize
\setlength{\tabcolsep}{4pt}
\begin{tabular}{lrrrr}
\toprule
Quantity & Clinical & \shortstack{Clinical\\reoptimized} & \shortstack{Optimized\\5 catheters} & \shortstack{Optimized\\3 catheters} \\
\midrule
Active catheters & 8 & 8 & 5 & 3 \\
Target D90 (Gy) & 7.00 & 7.00 & 7.00 & 7.00 \\
Target V100 (\%) & 89.99 & 89.99 & 90.01 & 89.99 \\
Target V125 (\%) & 69.09 & 55.55 & 47.60 & 53.01 \\
Target V150 (\%) & 42.89 & 27.71 & 25.03 & 28.48 \\
Target V200 (\%) & 20.11 & 12.11 & 11.61 & 14.23 \\
Bladder D2cc (Gy) & 1.83 & 1.74 & 1.53 & 1.76 \\
Rectum D2cc (Gy) & 1.46 & 1.59 & 1.23 & 1.54 \\
Sigmoid D2cc (Gy) & 2.06 & 2.11 & 1.68 & 1.99 \\
Bowel D2cc (Gy) & 0.75 & 0.73 & 0.62 & 0.72 \\
Right ureter D0.1cc (Gy) & 3.61 & 3.34 & 3.01 & 3.36 \\
Conformation number (CN) & 0.55 & 0.53 & 0.70 & 0.56 \\
Homogeneity index (HI) & 0.52 & 0.69 & 0.72 & 0.68 \\
Total dwell time (s) & 74.2 & 77.0 & 62.6 & 75.9 \\
Active dwells & 49 & 42 & 51 & 39 \\
Chord deviation, median (max) (mm) & 0.12 (0.50) & 0.12 (0.50) & 3.44 (3.95) & 3.75 (3.98) \\
Minimum radius of curvature (mm) & 225.1 & 225.1 & 68.9 & 68.8 \\
Optimization time (min) & -- & -- & 2.1 & 2.2 \\
\bottomrule
\end{tabular}
\par\smallskip\begin{minipage}{0.92\linewidth}\footnotesize\raggedright Dose endpoints and dwell times are after normalization to HR-CTV D90 = 7 Gy, with dwell times for a 40,820 U source. Active catheters have more than 1 s total dwell time, and active dwells more than 0.1 s.\end{minipage}

\end{table}

\subsection{Catheter geometry}
\label{subsec:geometry-runtime}
\begin{figure}[H]
\centering
\includegraphics[width=0.8\linewidth]{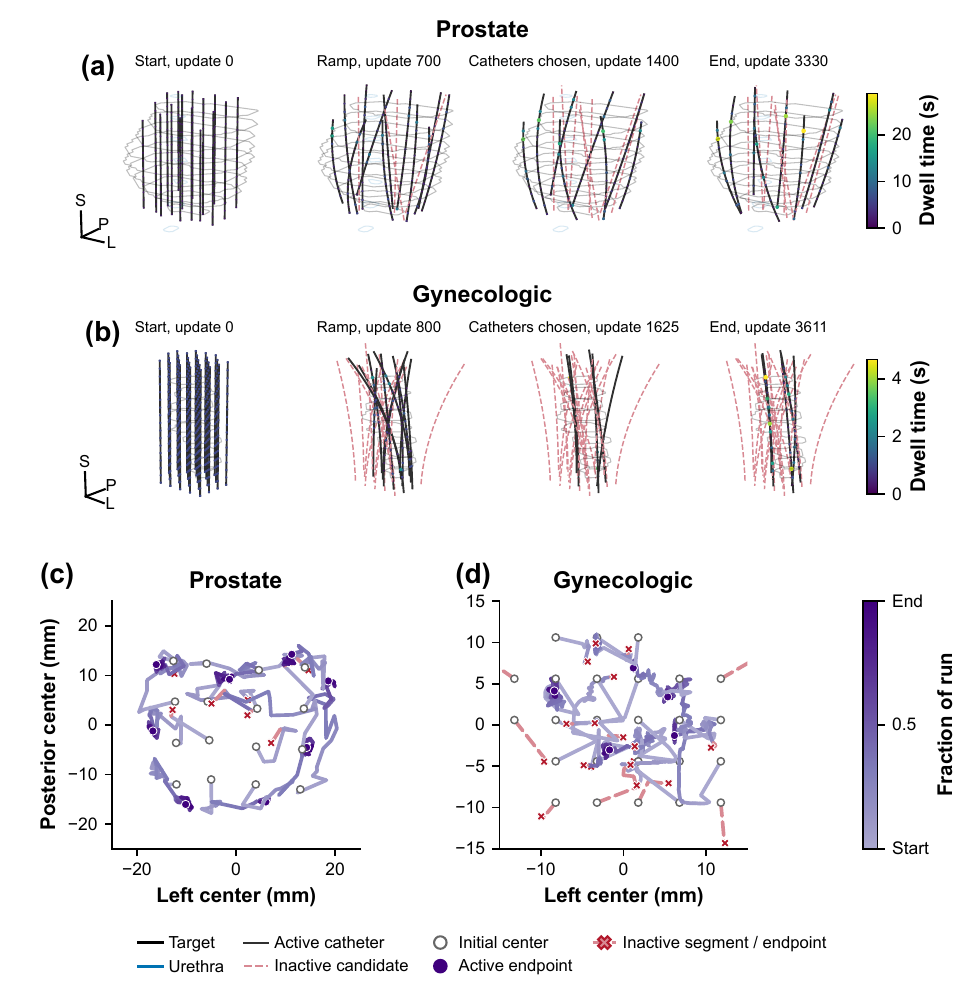}
\caption{Geometry, dwell loading, and motion of catheter centers during the optimizations for 8 prostate and 5 gynecologic catheters. \textbf{(a,b)} Geometry at the start of each run, midway through the ramp of the count weight (updates 700 and 800), at the first recorded update after the kept catheters were chosen (updates 1400 and 1625), and at the last update (3330 and 3611). Dark solid catheters exceed 1 s of dwell time and dashed catheters are inactive. \textbf{(c,d)} Mean transverse dwell coordinate of every candidate about the mean initial center, shaded from light to dark over the run and dashed while inactive.}
\label{fig:optimization-progress}
\end{figure}

\textbf{Figure~\ref{fig:optimization-progress}} shows the evolution of catheter positions and geometries from the initial straight configuration to the final curved trajectories during optimization. The loaded segments of the active catheters were 32 to 45 mm long for prostate and 18 to 38 mm for gynecologic planning. Catheter geometry characteristics including trajectory curvature and chord deviation are summarized in \textbf{Tables~\ref{tab:prostate-results} and \ref{tab:gyn-results}}. The prostate plans with 8 and 6 catheters had minimum radii of curvature of 45.5 and 43.5 mm, respectively, compared with 228.8 mm for the clinical catheters. The gynecologic plans with 5 and 3 catheters had minimum radii of 68.9 and 68.8 mm versus 225.1 mm for the clinical catheters. The maximum endpoint chord deviations for optimized plans were 4.36 mm and 3.98 mm for prostate and gynecologic plans, respectively, versus 0.49 mm and 0.50 mm for clinical plans. 

\subsection{Computational time}
\label{subsec:runtime}
Total measured optimization times were 2.8 and 3.0 min for the prostate plans with 8 and 6 catheters and 2.1 and 2.2 min for the gynecologic plans with 5 and 3 catheters (\textbf{Tables~\ref{tab:prostate-results} and \ref{tab:gyn-results}}). 

\section{Discussion}
\label{sec:discussion}

This study developed and evaluated a differentiable framework for simultaneous optimization of catheter positions, trajectory curvatures, and dwell times in HDR brachytherapy. It offers an inverse planning approach for curved catheter technologies, which could guide how tendon-driven needles are steered and how curved channels in 3D printed applicators are shaped for an individual patient.\citep{padasdao2024,laan2019,straathof2024} The main contribution is the propagation of dose objective gradients through both the catheter paths and the resulting source axes, so that retained paths and dwell times adapt together as other candidates are suppressed.

Existing approaches typically optimize dwell times after the catheter geometry has been established. These include manual forward planning of curved trajectories,\citep{padasdao2024} selection from predefined fixed candidate paths,\citep{wang2021,guthier2017,belanger2024} and simultaneous optimization of catheter positions and dwell times using bi-objective optimization.\citep{meer2020} Group sparsity approaches using alternating updates of curved paths and dwell times have also been demonstrated.\citep{frank2024} More recently, simulated annealing has been used to optimize needle paths around an inner layer dwell time optimization for 3D printed individualized templates in cervical cancer.\citep{yao2026} In contrast, the presented framework uses a differentiable formulation to propagate dose objective gradients through both catheter geometry and dwell times in a single backward pass for simultaneous updates of dwell times and continuous path parameters    

At matched target coverage, the two example applications showed different tradeoffs between plan quality and catheter count. For both disease sites, reoptimizing the clinical dwell times with the same objective lowered the objective value by 12.4\% for prostate and 72.2\% for gynecologic planning. After the reference optimization, optimizing catheter positions and curvature helped most for gynecologic planning. The objective was 62.8\% lower with 5 catheters and remained below the 8 catheter reference down to 3 catheters. For prostate, 8 optimized catheters replaced the 17 clinical catheters at a modest 6.5\% higher objective value than the reoptimized implant. This difference could reflect the clinical implants where the 17 prostate catheters sampled the target more densely. The 53\% catheter reduction from 17 to 8 catheters for prostate planning was of similar magnitude to the 46\% reduction across 20 prostate patients that Padasdao et al. summarized from their earlier work, from an average of 18.1 rectilinear needles to 9.8 curvilinear needles. Those trajectories were drawn manually and dwell times optimized with HIPO, with implantation demonstrated in a phantom.\citep{padasdao2024} The present inverse method selected and adjusted paths during dose optimization, although these catheter reductions were observed in one case per site and cannot establish a general reduction in catheter requirements. 

The dosimetric endpoints clarify the cost of reducing catheter count. Compared with the delivered prostate plan, the plan with 8 catheters lowered target V150 from 25.3\% to 20.0\%, V200 from 9.2\% to 8.1\%, and urethra D0.1cc from 15.8 to 15.4 Gy. However, this came at the cost of rectum and bladder D2cc increasing from 8.84 to 9.29 Gy and from 7.64 to 8.27 Gy, respectively. The objective accounted for most of the prostate V150 reduction, since dwell time reoptimization with 17 clinical catheters gave nearly the same V150 (20.00\% and 20.04\%) as the plan with 8 catheters. For gynecologic planning, the plan with 5 catheters lowered every OAR endpoint relative to the clinical plan, as target V150 fell from 42.9\% to 25.0\%, HI increased from 0.52 to 0.72, and CN increased from 0.55 to 0.70. The plan with 3 catheters retained a similar CN (0.56 versus 0.55), with lower target V200 (14.23\% versus 20.11\%) and rectum D2cc 0.08 Gy higher. Lower V150 and V125 are not always desirable because high dose within the target could contribute to tumor control. Target V125 decreased from 51.6\% to 43.8\% with 8 prostate catheters and from 69.1\% to 47.6\% with 5 gynecologic catheters. Total dwell time increased by 4.2\% for the prostate plan with 8 catheters and by 2.3\% for the gynecologic plan with 3 catheters. Fewer catheters may require longer dwell times because the remaining catheters must cover target tissue at greater distances, where dose falls off steeply.

An optimized configuration of fewer catheters is only useful if the trajectories can be manufactured and implanted. The framework addresses this directly through user defined bounds on catheter shift and bend, which set a minimum radius of curvature for every path the optimizer can produce. These bounds can be matched to the device used and validated during the commissioning process. The relevant limits used in this work were derived from devices that can produce curved trajectories or applicator channels. Padasdao et al. planned ten curvilinear prostate catheters for one patient with radii of curvature of 15.2 to 165.5 mm and implanted them in a tissue-mimicking phantom with a mean deviation of 1.27 mm using tendon-driven needles.\citep{padasdao2024} Laan et al. identified 35 mm as a practical minimum radius for 6F ProGuide needles in printed gynecologic applicators and recommended more than 50 mm when force feedback mattered.\citep{laan2019} Straathof et al. used a 50 mm constraint when planning curved channels for 3D printed patient-specific applicators.\citep{straathof2024} The gynecologic plans, with minimum radii of curvature of 68.9 and 68.8 mm for 5 and 3 catheters, satisfied that constraint. The prostate plans lay below it, at 45.5 mm for 8 catheters and 43.5 mm for 6, above the 35 mm practical minimum, whereas removing the bend penalty allowed a radius of 25 mm, below both. The bend limits used here, 4 mm for prostate and 12 mm for gynecologic planning, were chosen for this study and still require validation for a specific catheter type or applicator. Bounded curvature alone does not ensure insertion, however. Neither model enforced template hole positions, minimum catheter separation, clearance along the complete insertion path, or reliable passage of the afterloader cable and source, so the paths remain preplanning candidates. Applying the method to an implant would require these device and anatomical constraints and a separate mechanical assessment before clinical use.

The geometry controls demonstrate the utility of each penalty. Without the loading penalty, the catheters were nearly straight, with a minimum radius of curvature of 380 mm compared with 47 mm, and the dwell time outside PTV Loading increased from 2\% to 12\%. The bend penalty limited curvature at little cost, as removing the bend penalty increased the path curvature, lowering the minimum radius to 25 mm, while changing the objective function only slightly (2020 versus 2035). Removing the bend penalty brought neighboring paths closer (minimum separation of 6.68 mm versus 8.70 mm), while removing the loading penalty let straight paths spread outside PTV Loading (9.33 mm). Active paths remained more than 6 mm apart across all runs even without a separation constraint.

A major limitation of this study is that the method was evaluated for a single prostate and gynecologic case. The dosimetric gains and catheter reductions should therefore not be generalized as results may differ across patient anatomies and implant types. The cases were intended to demonstrate feasibility of the general purpose method, which applies wherever dose depends differentiably on source geometry, including curved channels in patient specific gynecologic applicators, catheter paths in surface applicators, and source orientation in directional brachytherapy. The study also did not model placement uncertainty, which earlier work considered when jointly selecting catheter configurations and dwell times.\citep{schulz2026} Fewer catheters could leave less redundancy if one were displaced or could not be loaded. Finally, physical dose accuracy in heterogeneous anatomy also requires validation because TG-43 represents dose in water. Model-based calculations can represent tissue composition, applicator attenuation, and finite scatter.\citep{beaulieu2012,sloboda2017,beaulieu2023} A learned dose model with gradients could replace TG-43, as demonstrated for joint source position and shield orientation optimization using neural implicit dose kernels in directional brachytherapy.\citep{schulz2026dir}

Optimization took minutes on a laptop CPU. Evaluating dose and gradients independently at sampled points could allow a GPU implementation to shorten computation time. Intraprocedure replanning could then hold implanted catheters fixed while optimizing the remaining paths and dwell times. This would require timely contours,\citep{wallat2026} measured catheter geometry from image guidance,\citep{fichtinger2006,fichtinger2008,popescu2015} and treatment of placement uncertainty.\citep{schulz2026} These applications provide directions for extending the joint framework through further planning and procedural validation.

\section{Conclusions}
\label{sec:conclusions}

This study demonstrated a differentiable framework that jointly optimizes catheter position, trajectory curvature, and dwell times in HDR brachytherapy, with catheter count as an input and path curvature bounded to a chosen device limit. For the prostate case, 8 optimized catheter positions and trajectories replaced 17 clinical catheters at a 6.5\% higher dose objective value. For gynecologic planning, 5 optimized catheter trajectories replaced 8 while lowering every OAR endpoint relative to the clinical  plan. The framework provides a general inverse planning approach for curved catheters and 3D printed applicator channels. Further evaluation is needed to assess dose tradeoffs across patients, insertion feasibility, and to establish clinical benefits. 

\section*{Acknowledgments}

\ifblind\else This work was supported by the National Cancer Institute SPORE program (P50CA269011), a University of Wisconsin-Madison Badger Challenge grant, and the AAPM/RSNA Doctoral Fellowship program. The authors thank Idarto Tanumihardjo for assistance with data anonymization. \fi OpenAI Codex and Anthropic Claude Code were used for code review and figure preparation. The authors reviewed all generated code and take responsibility for the content.

\section*{Data availability}

Patient imaging and treatment plan data are not publicly available because of patient privacy and institutional restrictions.


\bibliographystyle{medphys-ama}
\bibliography{references}

\begin{thebibliography}{10}

\bibitem{lessard2001}
Lessard E, Pouliot J. Inverse planning anatomy-based dose optimization for
  {HDR}-brachytherapy of the prostate using fast simulated annealing algorithm
  and dedicated objective function. \emph{Med Phys}. 2001;28(5):773-779.
  \href{https://doi.org/10.1118/1.1368127}{doi:10.1118/1.1368127}.

\bibitem{alterovitz2006}
Alterovitz R, Lessard E, Pouliot J, Hsu ICJ, O'Brien JF, Goldberg K.
  Optimization of {HDR} brachytherapy dose distributions using linear
  programming with penalty costs. \emph{Med Phys}. 2006;33(11):4012-4019.
  \href{https://doi.org/10.1118/1.2349685}{doi:10.1118/1.2349685}.

\bibitem{siauw2011}
Siauw T, Cunha A, Atamtürk A, Hsu IC, Pouliot J, Goldberg K. {IPIP}: A new
  approach to inverse planning for {HDR} brachytherapy by directly optimizing
  dosimetric indices. \emph{Med Phys}. 2011;38(7):4045-4051.
  \href{https://doi.org/10.1118/1.3598437}{doi:10.1118/1.3598437}.

\bibitem{deboeck2014}
De~Boeck L, Beliën J, Egyed W. Dose optimization in high dose rate
  brachytherapy: A literature review of quantitative models from 1990 to 2010.
  \emph{Oper Res Health Care}. 2014;3(2):80-90.
  \href{https://doi.org/10.1016/j.orhc.2013.12.004}{doi:10.1016/j.orhc.2013.12.004}.

\bibitem{moren2021}
Morén B, Larsson T, Tedgren {\AA}C. Optimization in treatment planning of high
  dose rate brachytherapy: review and analysis of mathematical models.
  \emph{Med Phys}. 2021;48(5):2057-2082.
  \href{https://doi.org/10.1002/mp.14762}{doi:10.1002/mp.14762}.

\bibitem{poulin2013}
Poulin E, Fekete CAC, Létourneau M, Fenster A, Pouliot J, Beaulieu L.
  Adaptation of the {CVT} algorithm for catheter optimization in high dose rate
  brachytherapy. \emph{Med Phys}. 2013;40(11):111724.
  \href{https://doi.org/10.1118/1.4826335}{doi:10.1118/1.4826335}.

\bibitem{sachpazidis2019}
Sachpazidis I, Hense J, Mavroidis P, Gainey M, Baltas D. Investigating the role
  of constrained {CVT} and {CVT} in {HIPO} inverse planning for {HDR}
  brachytherapy of prostate cancer. \emph{Med Phys}. 2019;46(7):2955-2968.
  \href{https://doi.org/10.1002/mp.13564}{doi:10.1002/mp.13564}.

\bibitem{guthier2017}
Guthier CV, Damato AL, Hesser JW, Viswanathan AN, Cormack RA. A fast inverse
  treatment planning strategy facilitating optimized catheter selection in
  image guided high dose rate interstitial gynecologic brachytherapy. \emph{Med
  Phys}. 2017;44(12):6117-6127.
  \href{https://doi.org/10.1002/mp.12590}{doi:10.1002/mp.12590}.

\bibitem{wang2021}
Wang C, Gonzalez Y, Shen C, Hrycushko B, Jia X. Simultaneous needle catheter
  selection and dwell time optimization for preplanning of high dose rate
  brachytherapy of prostate cancer. \emph{Phys Med Biol}. 2021;66(5):055028.
  \href{https://doi.org/10.1088/1361-6560/abd00e}{doi:10.1088/1361-6560/abd00e}.

\bibitem{frank2023}
Frank CH, Ramesh P, Lyu Q, et al. Analytical {HDR} prostate brachytherapy
  planning with automatic catheter and isotope selection. \emph{Med Phys}.
  2023;50(10):6525-6534.
  \href{https://doi.org/10.1002/mp.16677}{doi:10.1002/mp.16677}.

\bibitem{schulz2026}
Schulz JB, Bednarz BP, Floberg JM, Slagowski JM. Robust optimization of
  catheter positions and dwell times for {HDR} prostate brachytherapy.
  \emph{Med Phys}. 2026;53(9):e70640.
  \href{https://doi.org/10.1002/mp.70640}{doi:10.1002/mp.70640}.

\bibitem{meer2020}
van~der Meer MC, Bosman PAN, Niatsetski Y, et al. Bi-objective optimization of
  catheter positions for high dose rate prostate brachytherapy. \emph{Med
  Phys}. 2020;47(12):6077-6086.
  \href{https://doi.org/10.1002/mp.14505}{doi:10.1002/mp.14505}.

\bibitem{yao2026}
Yao Q, Wang K, Liu B, et al. Integrated optimization of needle paths and dwell
  time for individualized template guided interstitial brachytherapy. \emph{Med
  Phys}. 2026;53(4):e70411.
  \href{https://doi.org/10.1002/mp.70411}{doi:10.1002/mp.70411}.

\bibitem{lin2026}
Lin S, Ouyang Y, Gu H, et al. Toward fully automated pre-implantation planning
  for cervical cancer brachytherapy: a template-guided multi-criteria
  optimization framework for catheter placement and dose distribution.
  \emph{Phys Med Biol}. 2026;71(6):065004.
  \href{https://doi.org/10.1088/1361-6560/ae50c7}{doi:10.1088/1361-6560/ae50c7}.

\bibitem{wangt2026}
Wang T, Beaudry J, Aramburu~N{\'u}{\~n}ez D, et al. Automatic treatment
  planning using reinforcement learning for high-dose-rate prostate
  brachytherapy. \emph{Phys Med Biol}. 2026;71(16):165008.
  \href{https://doi.org/10.1088/1361-6560/ae968b}{doi:10.1088/1361-6560/ae968b}.

\bibitem{padasdao2024}
Padasdao B, Imanaka R, Podder TK, Konh B. Curvilinear catheter implantation in
  {HDR} prostate brachytherapy: feasibility study. \emph{Med Phys}.
  2024;51(9):6332-6347.
  \href{https://doi.org/10.1002/mp.17113}{doi:10.1002/mp.17113}.

\bibitem{laan2019}
Laan RC, Nout RA, Dankelman J, van~de Berg NJ. {MRI}-driven design of
  customised {3D} printed gynaecological brachytherapy applicators with curved
  needle channels. \emph{3D Print Med}. 2019;5(1):8.
  \href{https://doi.org/10.1186/s41205-019-0047-x}{doi:10.1186/s41205-019-0047-x}.

\bibitem{straathof2024}
Straathof R, van Vliet-P{\'e}rez SM, Kolkman-Deurloo IK, et al. Automated
  planning of curved needle channels in {3D} printed patient-tailored
  applicators for cervical cancer brachytherapy. \emph{Phys Med Biol}.
  2024;69(23):235007.
  \href{https://doi.org/10.1088/1361-6560/ad8b08}{doi:10.1088/1361-6560/ad8b08}.

\bibitem{garg2013}
Garg A, Patil S, Siauw T, et al. An algorithm for computing customized {3D}
  printed implants with curvature constrained channels for enhancing
  intracavitary brachytherapy radiation delivery. In: \emph{2013 IEEE
  International Conference on Automation Science and Engineering (CASE)};
  2013:466-473.
  \href{https://doi.org/10.1109/CoASE.2013.6654002}{doi:10.1109/CoASE.2013.6654002}.

\bibitem{patil2015}
Patil S, Pan J, Abbeel P, Goldberg K. Planning curvature and torsion
  constrained ribbons in {3D} with application to intracavitary brachytherapy.
  \emph{IEEE Trans Autom Sci Eng}. 2015;12(4):1332--1345.
  \href{https://doi.org/10.1109/TASE.2015.2475121}{doi:10.1109/TASE.2015.2475121}.

\bibitem{frank2024}
Frank CH, Ramesh P, Lyu Q, et al. {PO0110}: Treatment planning with clinically
  feasible curved catheter trajectory prediction for {HDR} prostate
  brachytherapy. \emph{Brachytherapy}. 2024;23(6):S88-S89.
  \href{https://doi.org/10.1016/j.brachy.2024.08.128}{doi:10.1016/j.brachy.2024.08.128}.

\bibitem{wieser2017}
Wieser HP, Cisternas E, Wahl N, et al. Development of the open-source dose
  calculation and optimization toolkit {matRad}. \emph{Med Phys}.
  2017;44(6):2556-2568.
  \href{https://doi.org/10.1002/mp.12251}{doi:10.1002/mp.12251}.

\bibitem{liang2022}
Liang B, Wei R, Zhang J, et al. Applying {PyTorch} toolkit to plan optimization
  for circular cone based robotic radiotherapy. \emph{Radiat Oncol}.
  2022;17(1):82.
  \href{https://doi.org/10.1186/s13014-022-02045-y}{doi:10.1186/s13014-022-02045-y}.

\bibitem{simko2026}
Simk{\'o} A, Kronsteiner M, Glatzer S, et al. A physics-informed, plug-and-play
  dose engine for gradient based radiotherapy treatment planning. \emph{arXiv}
  [Preprint]. 2025.
  \href{https://doi.org/10.48550/arXiv.2512.18863}{doi:10.48550/arXiv.2512.18863}.

\bibitem{wang2026}
Wang H, Sun W, Xia W, Liang B. End-to-end differentiable volumetric modulated
  arc therapy optimization via computation graph-driven automatic
  differentiation. \emph{Med Phys}. 2026;53(10):e70685.
  \href{https://doi.org/10.1002/mp.70685}{doi:10.1002/mp.70685}.

\bibitem{jerg2024}
Jerg KI, Okonkwo ECN, Giordano FA, Abo-Madyan Y, Momm F, Hesser JW. Real-time
  definition of single seed placement sensitivity in low-dose rate prostate
  brachytherapy. \emph{Brachytherapy}. 2024;23(2):224-236.
  \href{https://doi.org/10.1016/j.brachy.2023.10.006}{doi:10.1016/j.brachy.2023.10.006}.

\bibitem{rivard2004}
Rivard MJ, Coursey BM, DeWerd LA, et al. Update of {AAPM} Task Group No. 43
  Report: A revised {AAPM} protocol for brachytherapy dose calculations.
  \emph{Med Phys}. 2004;31(3):633-674.
  \href{https://doi.org/10.1118/1.1646040}{doi:10.1118/1.1646040}.

\bibitem{beaulieu2012}
Beaulieu L, Carlsson~Tedgren {\AA}, Carrier JF, et al. Report of the Task Group
  186 on model based dose calculation methods in brachytherapy beyond the
  {TG}-43 formalism: Current status and recommendations for clinical
  implementation. \emph{Med Phys}. 2012;39(10):6208-6236.
  \href{https://doi.org/10.1118/1.4747264}{doi:10.1118/1.4747264}.

\bibitem{perezcalatayud2012}
P{\'e}rez-Calatayud J, Ballester F, Das RK, et al. Dose calculation for
  photon-emitting brachytherapy sources with average energy higher than 50 keV:
  report of the {AAPM} and {ESTRO}. \emph{Med Phys}. 2012;39(5):2904-2929.
  \href{https://doi.org/10.1118/1.3703892}{doi:10.1118/1.3703892}.

\bibitem{nguyen2020}
Nguyen D, McBeth R, Sadeghnejad~Barkousaraie A, et al. Incorporating human and
  learned domain knowledge into training deep neural networks: A differentiable
  dose volume histogram and adversarial inspired framework for generating
  {Pareto} optimal dose distributions in radiation therapy. \emph{Med Phys}.
  2020;47(3):837-849.
  \href{https://doi.org/10.1002/mp.13955}{doi:10.1002/mp.13955}.

\bibitem{zhang2020}
Zhang T, Bokrantz R, Olsson J. Direct optimization of dose--volume histogram
  metrics in radiation therapy treatment planning. \emph{Biomed Phys Eng
  Express}. 2020;6(6):065018.
  \href{https://doi.org/10.1088/2057-1976/abb5ea}{doi:10.1088/2057-1976/abb5ea}.

\bibitem{kingma2015}
Kingma DP, Ba J. {Adam}: a method for stochastic optimization. In:
  \emph{Proceedings of the 3rd International Conference on Learning
  Representations (ICLR)}; 2015.
  \href{https://doi.org/10.48550/arXiv.1412.6980}{doi:10.48550/arXiv.1412.6980}.

\bibitem{hoskin2013}
Hoskin PJ, Colombo A, Henry A, et al. {GEC}/{ESTRO} recommendations on high
  dose rate afterloading brachytherapy for localised prostate cancer: an
  update. \emph{Radiother Oncol}. 2013;107(3):325-332.
  \href{https://doi.org/10.1016/j.radonc.2013.05.002}{doi:10.1016/j.radonc.2013.05.002}.

\bibitem{morton2014}
Morton GC. High dose rate brachytherapy boost for prostate cancer: rationale
  and technique. \emph{J Contemp Brachytherapy}. 2014;6(3):323-330.
  \href{https://doi.org/10.5114/jcb.2014.45759}{doi:10.5114/jcb.2014.45759}.

\bibitem{henry2022}
Henry A, Pieters BR, Siebert FA, Hoskin P. {GEC}-{ESTRO} {ACROP} prostate
  brachytherapy guidelines. \emph{Radiother Oncol}. 2022;167:244-251.
  \href{https://doi.org/10.1016/j.radonc.2021.12.047}{doi:10.1016/j.radonc.2021.12.047}.

\bibitem{potter2018}
P{\"o}tter R, Tanderup K, Kirisits C, et al. The {EMBRACE} {II} study: the
  outcome and prospect of two decades of evolution within the {GEC}-{ESTRO}
  {GYN} working group and the {EMBRACE} studies. \emph{Clin Transl Radiat
  Oncol}. 2018;9:48-60.
  \href{https://doi.org/10.1016/j.ctro.2018.01.001}{doi:10.1016/j.ctro.2018.01.001}.

\bibitem{vantriet1997}
van't Riet A, Mak ACA, Moerland MA, Elders LH, van~der Zee W. A conformation
  number to quantify the degree of conformality in brachytherapy and external
  beam irradiation: application to the prostate. \emph{Int J Radiat Oncol Biol
  Phys}. 1997;37(3):731-736.
  \href{https://doi.org/10.1016/S0360-3016(96)00601-3}{doi:10.1016/S0360-3016(96)00601-3}.

\bibitem{wu1988}
Wu A, Ulin K, Sternick ES. A dose homogeneity index for evaluating $^{192}${Ir}
  interstitial breast implants. \emph{Med Phys}. 1988;15(1):104--107.
  \href{https://doi.org/10.1118/1.596152}{doi:10.1118/1.596152}.

\bibitem{belanger2024}
Bélanger C, Aubin S, Lavallée MC, Beaulieu L. Simultaneous catheter and
  multicriteria optimization for {HDR} cervical cancer brachytherapy with a
  complex intracavity/interstitial applicator. \emph{Med Phys}.
  2024;51(3):2128-2143.
  \href{https://doi.org/10.1002/mp.16874}{doi:10.1002/mp.16874}.

\bibitem{sloboda2017}
Sloboda RS, Morrison H, Cawston-Grant B, Menon GV. A brief look at model based
  dose calculation principles, practicalities, and promise. \emph{J Contemp
  Brachytherapy}. 2017;9(1):79-88.
  \href{https://doi.org/10.5114/jcb.2017.65849}{doi:10.5114/jcb.2017.65849}.

\bibitem{beaulieu2023}
Beaulieu L, Ballester F, Granero D, et al. {AAPM} {WGDCAB} Report 372: a joint
  {AAPM}, {ESTRO}, {ABG}, and {ABS} report on commissioning of model based dose
  calculation algorithms in brachytherapy. \emph{Med Phys}.
  2023;50(8):e946--e960.
  \href{https://doi.org/10.1002/mp.16571}{doi:10.1002/mp.16571}.

\bibitem{schulz2026dir}
Schulz JB, Trestrail A, Floberg JM, Bednarz BP, Slagowski JM. Simultaneous
  source position and continuous shield orientation optimization for
  directional brachytherapy via neural implicit dose kernels (abstract).
  \emph{Int J Radiat Oncol Biol Phys}. 2026;126(1):S271.
  \href{https://doi.org/10.1016/j.ijrobp.2026.06.573}{doi:10.1016/j.ijrobp.2026.06.573}.

\bibitem{wallat2026}
Wallat EM, Schulz JB, Floberg JM, Cooley G, Bednarz BP, Slagowski JM. Deep
  learning auto-contouring of target and organs-at-risk on post catheter
  implant {CT} images for prostate {HDR} brachytherapy. \emph{J Appl Clin Med
  Phys}. 2026;27(9):e70748.
  \href{https://doi.org/10.1002/acm2.70748}{doi:10.1002/acm2.70748}.

\bibitem{fichtinger2006}
Fichtinger G, Burdette EC, Tanacs A, et al. Robotically assisted prostate
  brachytherapy with transrectal ultrasound guidance phantom experiments.
  \emph{Brachytherapy}. 2006;5(1):14-26.
  \href{https://doi.org/10.1016/j.brachy.2005.10.003}{doi:10.1016/j.brachy.2005.10.003}.

\bibitem{fichtinger2008}
Fichtinger G, Fiene JP, Kennedy CW, et al. Robotic assistance for
  ultrasound-guided prostate brachytherapy. \emph{Med Image Anal}.
  2008;12(5):535-545.
  \href{https://doi.org/10.1016/j.media.2008.06.002}{doi:10.1016/j.media.2008.06.002}.

\bibitem{popescu2015}
Popescu T, Kacsó AC, Pisla D, Kacsó G. Brachytherapy next generation: robotic
  systems. \emph{J Contemp Brachytherapy}. 2015;7(6):510-514.
  \href{https://doi.org/10.5114/jcb.2015.56769}{doi:10.5114/jcb.2015.56769}.

\end{thebibliography}
\end{document}